\documentclass[a4paper, 11pt]{article}
\usepackage[margin=2.5cm]{geometry}
\usepackage{amsmath}
\usepackage{graphicx} 
\usepackage{setspace}
\usepackage{cite}
\usepackage{hyperref}
\usepackage{siunitx}
\usepackage{placeins}

\begin{document}

\title{Quantification of elastic anisotropy for differentiating myoblasts based on nematic liquid crystal modeling}
\author{Tomoharu Takaki\thanks{takagi-tomoharu140@g.ecc.u-tokyo.ac.jp}, Takaaki Nara, and Hiroki Miyazako\thanks{hiroki-miyazako@g.ecc.u-tokyo.ac.jp}}
\maketitle

\begin{abstract}
    In the field of active nematics, significant attention has recently been focused on modeling myoblast alignment as nematic liquid crystals, where the nematic alignment is determined by elastic anisotropy based on splay and bend deformations.
    Although existing studies assumed constant elastic anisotropy, the elastic anisotropy of myoblasts may vary as they elongate during differentiation, similar to the case of the polymerization of actin filaments.
    Here, we quantify the elastic anisotropy of myoblasts during differentiation by fitting experimental data on cell alignment around a topological defect to a theoretical model.
    We observed a difference in cell alignment around a topological defect before and after differentiation.
    Furthermore, our results reveal a statistically significant decrease in elastic anisotropy, indicating that cell populations change toward favoring bend deformation as differentiation progresses.
    Our findings suggest that the decrease in elastic anisotropy during myoblast differentiation is consistent with an actin filament system, considering the elongation of cytoskeletal filaments. 
\end{abstract}

\section{Introduction}
Muscle tissue engineering \cite{ostrovidov_skeletal_2014, schatzlein_recent_2022} has recently been applied to biorobots \cite{morimoto_biohybrid_2018, ren_biohybrid_2025, cordelle_skeletal_2025}, cultured meat \cite{nie_scalable_2025, seibert_trends_2025, gu_scaling_2025}, and regenerative medicine \cite{qi_advancements_2025}. 
For the reconstruction of muscle tissues, many studies use myoblasts, which can differentiate into myocytes and fuse into longer myotubes \cite{abmayr_myoblast_2012}.
These cells tend to align with each other and exhibit long-range orientational order, which affects the physical performance of reconstructed muscular tissues.
Specifically, the cells contract along their direction of mutual alignment, which leads to the generation of contractile force by the cell population \cite{feinberg_muscular_2007, sun_optimizing_2013}.
Such high cell alignment also promotes cellular differentiation and tissue regeneration \cite{li_engineering_2014, wu_scalable_2023,  kim_graft_2020}.
Furthermore, it has been demonstrated that self-folding living tissues can be created by focusing on the alignment order of myoblasts \cite{jin_self-folding_2026}.
Therefore, physical modeling of cell alignment \cite{blanch-mercader_integer_2021,miyazako_predictive_2024, le_toquin_extracellular-matrix_2026} is important in muscle tissue engineering because the cell orientational order is related to tissue functions and structures.

To predict the alignment of spindle-shaped cells such as myoblasts, recent studies have focused on nematic liquid crystal theory \cite{kemkemer_elastic_2000, kawaguchi_topological_2017, duclos_topological_2017, li_mechanism_2017, he_theoretical_2020, endresen_topological_2021, zhao_integer_2025, rembert_nematic_2026, le_toquin_extracellular-matrix_2026} because the orientational order of spindle-shaped cells is similar to that of nematic liquid crystal molecules \cite{gennes_physics_1993, doostmohammadi_active_2018}.
Several studies have demonstrated that the nematic liquid crystal model is consistent with experimental cell alignment behavior \cite{miyazako_predictive_2024, blanch-mercader_integer_2021, guillamat_integer_2022, le_toquin_extracellular-matrix_2026}.
For example, Le Toquin et al. \cite{le_toquin_extracellular-matrix_2026} modeled the increase in cellular stress during myoblast differentiation based on nematic liquid crystals.

When modeling myoblasts as nematic liquid crystals, existing studies have usually adopted the one-constant approximation, which assumes equal contributions of two elastic deformations, namely splay and bend deformations \cite{miyazako_predictive_2024, blanch-mercader_integer_2021, guillamat_integer_2022}.
However, the increase in cell length during myoblast differentiation may change elastic anisotropy, which represents relative contributions of splay and bend deformations.
Zhang et al. \cite{zhang_interplay_2018} demonstrated that elastic anisotropy changes depending on the molecular length of actin filaments, which are cytoskeletal proteins that contribute to cell alignment and can be viewed as nematic liquid crystals.
Specifically, by measuring the nematic alignment around singular points (topological defects), they showed that actin filaments favor bend deformation over splay deformation when the filament length is sufficiently short.
On the other hand, the filaments favor splay deformation when their length increases but remains sufficiently short relative to the persistence length, which represents the length scale over which the filaments can be viewed as rigid rods.

Because of its fundamental role in governing nematic alignment, elastic anisotropy has been measured for various liquid crystal materials \cite{hudson_frank_1989, brugues_probing_2008, majumdar_elastic_2011}.
In addition to such non-biological nematic liquid crystals, the elastic anisotropy of biological cells has been evaluated \cite {blanch-mercader_integer_2021, murali_splay_2025, rembert_nematic_2026}. 
In particular, the elastic anisotropy of myoblasts before differentiation was evaluated by Blanch-Mercader et al. \cite{blanch-mercader_integer_2021}, who reported that splay and bend deformations are equally likely to occur in myoblast populations.
However, considering the study of Zhang et al. \cite{zhang_interplay_2018} and cell fusion during differentiation, it is hypothesized that the elastic anisotropy of myoblasts varies depending on the degree of differentiation, which has not been fully investigated.
Therefore, elastic anisotropy should be quantified to examine the consistency between myoblast differentiation and actin filament polymerization.

In this study, we aim to quantify the elastic anisotropy of myoblasts during differentiation. 
To this end, we focus on cell alignment around each topological defect obtained in a microscopy image.
Specifically, elastic anisotropy is estimated by fitting the experimentally measured alignment around a defect to a corresponding theoretical model, following a method established in previous studies \cite{hudson_frank_1989, zhang_interplay_2018, blanch-mercader_integer_2021}.
Using this approach, we observe the cell alignment and corresponding elastic anisotropy during myoblast differentiation.
Furthermore, we examine how these quantities depend on the image-processing parameters used to calculate cell alignment.
These parameters govern the spatial scale around defects, which changes due to cell elongation during myoblast differentiation.

\section{Methods}
\subsection{Cell culture}
\label{sec:cell_culture}
We cultured mouse myoblasts (C2C12) supplied by the RIKEN BioResource Center (RCB0987) to observe their differentiation into myotubes. For passaging, we prepared a growth medium by mixing Dulbecco's modified Eagle medium (low glucose, 08456-65, NACALAI TESQUE, Japan) with 10\% fetal bovine serum (S-FBS-NL-015, Serana Europe, Germany) and 1\% penicillin--streptomycin (26253-84, NACALAI TESQUE). C2C12 cells were cultured in the growth medium and maintained in an incubator at $37\,^\circ\text{C}$ and 5\% $\mathrm{CO_2}$. The cells were passaged every 2 or 3 days with trypsin-EDTA solution (35554-64, NACALAI TESQUE). 
The passage numbers of the C2C12 cells were 28 for the main experiment and 32 for a separate experiment.

For differentiation, we prepared a differentiation medium by mixing Dulbecco's modified Eagle medium (low glucose, 08456-65, NACALAI TESQUE) with 2\% horse serum (26050070, Thermo Fisher Scientific, USA) and 1\% penicillin–streptomycin (26253-84, NACALAI TESQUE). For fluorescence microscopy observation, we cultured C2C12 cells on glass--bottom dishes coated with fibronectin as follows. Prior to cell seeding, the glass was covered with fibronectin solution (063-05591, Fujifilm Wako Pure Chemical Corporation, Japan) diluted to 1:200 in D-PBS(-) (14249-95, NACALAI TESQUE) and the dishes were placed in a incubator for 1 h. Then, the solution was aspirated and the glass was rinsed with D-PBS(-), followed by the seeding of cells in the growth medium. The growth medium was replaced with the differentiation medium 1 day after seeding (Day 0). The differentiation medium was refreshed every 2 days (Day 2 and Day 4).

On Days 1, 3, and 5, the cells were fixed with 4\% paraformaldehyde in phosphate buffer solution (161-20141, Fujifilm Wako Pure Chemical Corporation, Japan) and rinsed with D-PBS(-) three times. Then, the fixed samples were treated with 0.1\% Triton-X (1.12298, Merck, Germany) in D-PBS(-) for 15 min at room temperature and rinsed with D-PBS(-). After the treatment, the samples were covered with a fluorescent staining solution composed of DAPI (340-07971, Fujifilm Wako Pure Chemical Corporation), rhodamine phalloidin (ab235138, Abcam, United Kingdom) and myosin 4 monoclonal antibody conjugated with Alexa Fluor™ 488 (53-6503-82, Thermo Fisher Scientific) diluted with D-PBS(-) for 1 h at room temperature. The dilution ratios were 1:500, 1:400, and 1:100, respectively. Finally, the samples were rinsed with D-PBS(-) three times. The fluorescence images of the stained samples were acquired using a benchtop imaging system (APEXVIEW APX100, Evident, Japan) equipped with a $10\times$ objective lens (UPLFLN10X2PH-2) and filter cubes (U-FUNA, U-FBNA, U-FGW). Stitched cell images were acquired using a motorized stage.

\subsection{Area fraction analysis of myosin heavy chain and nucleus}
To quantify the progression of myoblast differentiation, we measured the area fraction of myosin heavy chain (MyHC)-expressing cells for each culture day. 
Specifically, binary mask images were generated from MyHC fluorescence images ($14.4\,\unit{\milli\metre} \times 14.4\,\unit{\milli\metre}$) by adjusting image contrast and thresholding image intensity using the Brightness/Contrast and Threshold tools in Fiji \cite{schindelin_fiji_2012}.
The contrast setting and threshold value were manually selected and shared for all images.
The area fraction for each culture day was subsequently calculated from the corresponding binary mask images.

For the evaluation of cell density, we determined the nuclear area fraction from DAPI fluorescence images ($14.4\,\unit{\milli\metre} \times 14.4\,\unit{\milli\metre}$) using the Brightness/Contrast and Threshold tools in Fiji, in the same manner as for the MyHC images.

\subsection{Image analysis of actin filament alignment}
\label{sec:image_analysis}
\begin{figure*}[!t]
    \centering
    \includegraphics[width=\columnwidth]{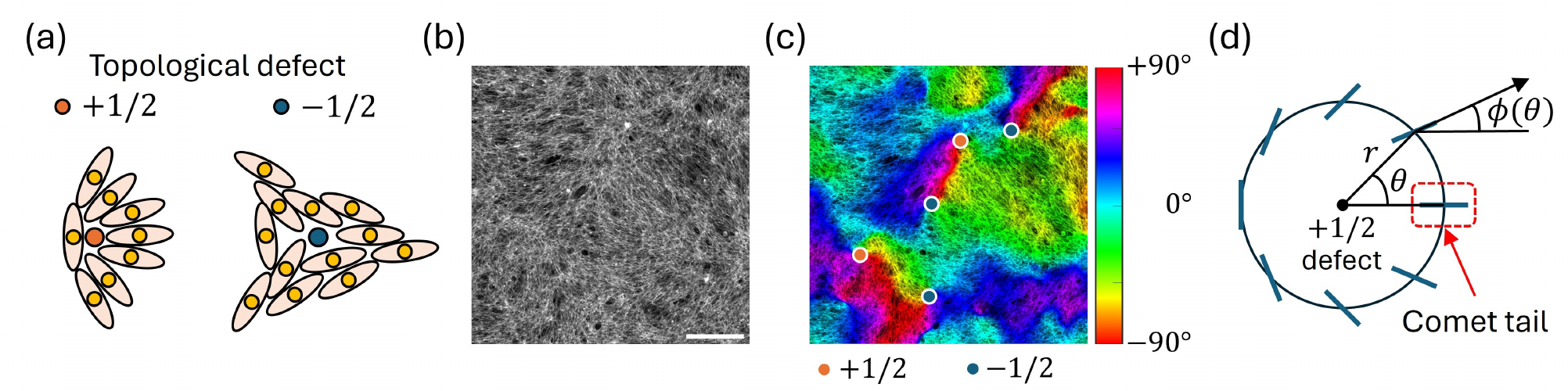}
    \caption{
        (a) Schematics of $+1/2$ and $-1/2$ topological defects.
        (b, c) Representative fluorescence images of actin filaments (b) and their corresponding colormap of filament orientation (c). 
        Scale bar in (b): $500\,\unit{\micro\metre}$. 
        Red and blue points in (c) represent $+1/2$ and $-1/2$ topological defects, respectively.
        (d) Schematic of $+1/2$ topological defects.
    }
    \label{fig:image_analysis_flow}
\end{figure*}
To evaluate changes in elastic anisotropy during differentiation, it is necessary to quantify cell alignment around singular (topological defects), where the alignment cannot be defined.
In two-dimensional nematic liquid crystals, there exist two types of topological defects, namely $+1/2$ and $-1/2$ defects, around which cell alignment rotates by $+180^\circ$ and $-180^\circ$, respectively [Fig.~\ref{fig:image_analysis_flow}(a)].
We focused on alignment around a $+1/2$ defect because the $+1/2$ defect exhibits a larger angle change due to elastic anisotropy than that for the $-1/2$ defect \cite{hudson_frank_1989}, making it easier to measure the elastic anisotropy, as discussed in Sec.~\ref{sec:principle}.
To quantify this alignment, we calculated the cell orientation using the OrientationJ plugin for Fiji \cite{puspoki_transforms_2016} based on fluorescence images of actin filaments.
The OrientationJ plugin utilizes the structure tensor analysis, where local orientation is derived from the averaged products of spatial intensity gradients within local subwindows.
The subwindow size was set to $28.8\,\unit{\micro\metre} \times 28.8\,\unit{\micro\metre}$ unless otherwise specified.
Orientation images were generated for each culture day from the fluorescence images of actin filaments with a size of $14.4\,\unit{\milli\metre} \times 14.4\,\unit{\milli\metre}$.
From the local alignment angle of actin filaments $\phi(x, y)$, the following scalar order parameter $S$ was calculated:
\begin{equation}
    S = \sqrt{\langle\cos2\phi\rangle^2 + \langle\sin2\phi\rangle^2},
\end{equation}
where $\langle\cdot\rangle$ is the spatial average in a $10\,\unit{\micro\metre} \times 10\,\unit{\micro\metre}$ area.
Local minima of the order parameter $S$ were identified as candidate locations for $+1/2$ topological defects.
Each candidate point was then verified as a $+1/2$ defect by calculating its winding number.
For example, based on the fluorescence image of actin filaments [Fig.~\ref{fig:image_analysis_flow}(b)], we can obtain the orientation field with its topological defects [Fig.~\ref{fig:image_analysis_flow}(c)] using the aforementioned method.
For each $+1/2$ topological defect, the cytoskeletal orientation $\phi$ was calculated in a polar coordinate system with its origin at the defect [Fig.~\ref{fig:image_analysis_flow}(d)]. 
The distance from the $+1/2$ topological defect was set to $28.8\,\unit{\micro\metre}$ unless otherwise specified.
In addition, $\theta = 0^\circ$ was defined to correspond to the comet tail, where the radial direction is parallel to the local cell orientation.
We omitted $+1/2$ topological defects that had multiple comet tails from further analysis. 
Such defects accounted for approximately 10\% of the total observed defects for each culture day.

\subsection{Quantification of elastic anisotropy}
\label{sec:principle}
\begin{figure}[!t]
    \centering
    \includegraphics[width=0.7\columnwidth]{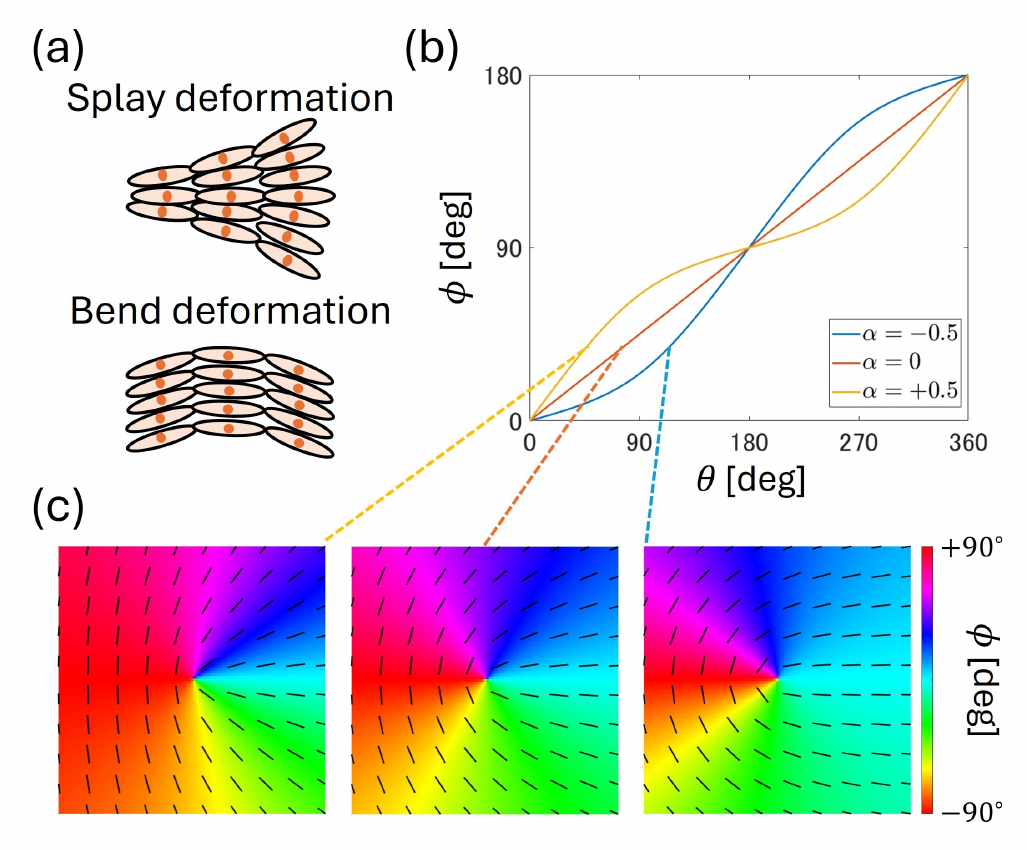}
    \caption{
        Measurement principle of elastic anisotropy.
        (a) Two elastic deformation modes of nematic liquid crystals.
        (b) Relationship between the polar angle $\theta$ and orientation angle $\phi$ for various $\alpha$ values obtained by numerically solving the theoretical expression.
        (c) Orientation field $\phi$ corresponding to each curve in (b).
        The color maps and black lines represent the local cell alignment.
    }
    \label{fig:principle}
\end{figure}

\begin{figure*}[!t]
    \centering
    \includegraphics[width=\columnwidth]{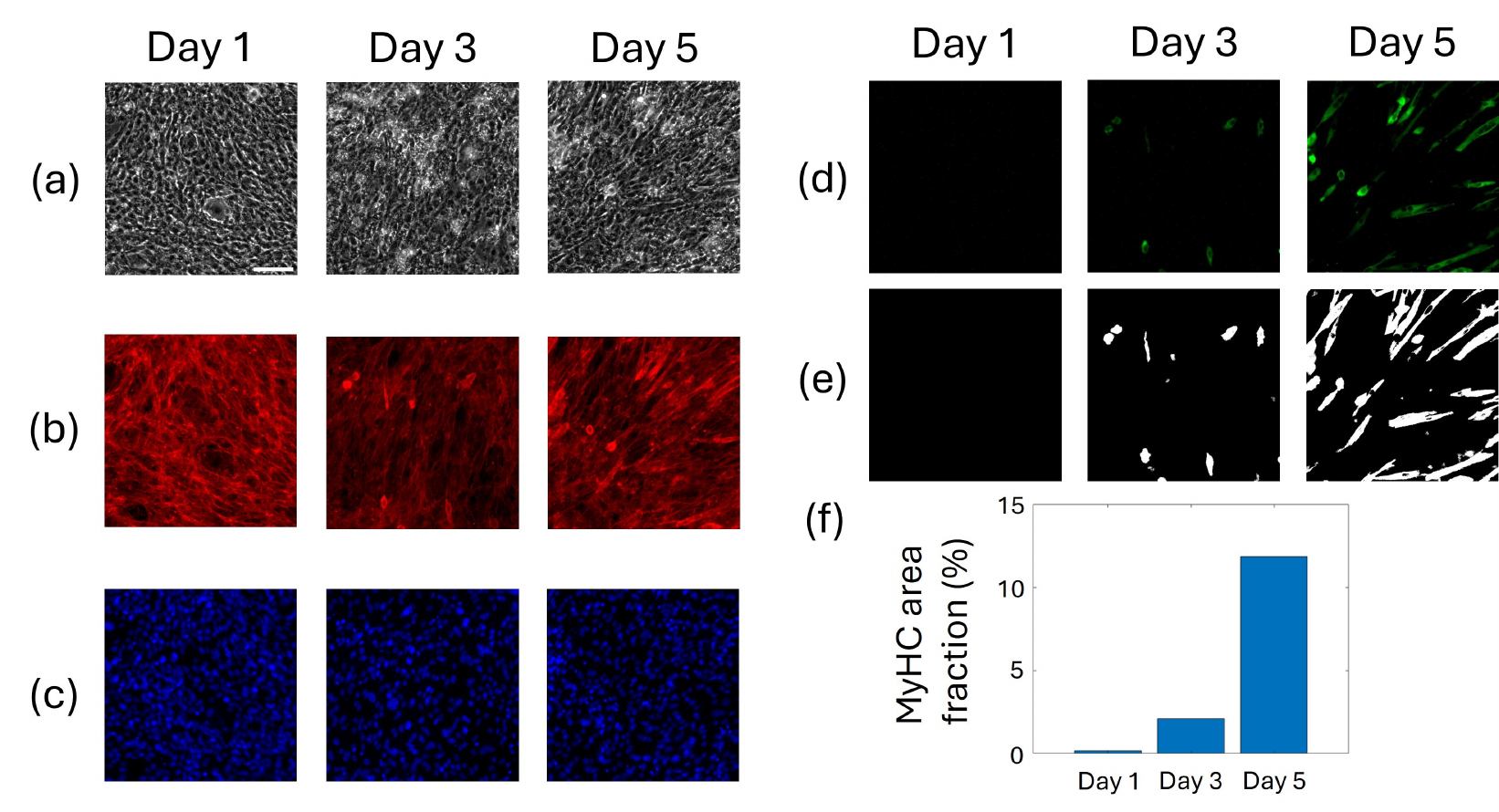}
    \caption{
        (a--d) Microscopic images of cell culture. 
        (a) Phase-contrast images.
        (b--d) Fluorescence images of (b) actin filaments, (c) cell nuclei, and (d) MyHC.
        Scale bar: $100\,\unit{\micro\metre}$.
        (e) Binary mask images of MyHC-expressing cells generated from (d).
        (f) Area fraction of MyHC-expressing cells for each day.
    }
    \label{fig:culture_experiment}
\end{figure*}

We modeled the actin filament alignment of muscle cells using nematic liquid crystal theory.
The nematic elasticity is modeled by the following Frank elastic energy density:
\begin{equation}
    \label{eq:Frank_energy}
    f = \frac{1}{2}K_1(\nabla\cdot\mathbf{n})^2 + \frac{1}{2}K_3(\nabla\times\mathbf{n})^2, 
\end{equation}
where $\mathbf{n} = \mathbf{n}(x, y)$ denotes the unit vector representing the cell orientation at each position.
The first and second terms represent the energy increases corresponding to splay and bend deformations, respectively [Fig.~\ref{fig:principle}(a)].
$K_1$ and  $K_3$ denote the Frank elastic constants for the respective deformation modes.
$K_1 < K_3$ indicates that splay deformations are energetically more favorable than bend deformations.
Conversely, $K_1 > K_3$ indicates that bend deformations are energetically more favorable.

Elastic anisotropy, which represents the contribution of splay and bend deformations and governs cell alignment, can be estimated from nematic alignment around a $+1/2$ topological defect \cite{blanch-mercader_integer_2021, hudson_frank_1989, zhang_interplay_2018}.
The theoretical formula for nematic alignment close to a $+1/2$ topological defect can be derived as follows \cite{dzyaloshinskii_theory_1970}.
We define the polar coordinates $(r, \theta)$ with the origin at a $+1/2$ topological defect, as shown in Fig.~\ref{fig:image_analysis_flow}(d).
$\theta = 0^\circ$ corresponds to the angle of the comet tail, where the radial direction is parallel to the cell orientation angle $\phi$.
We define the difference between the cell orientation and the radial direction as $\psi = \phi - \theta$.
Assuming that $\psi$ is independent of $r$, the Euler-Lagrange equation for Eq.~\eqref{eq:Frank_energy} can be derived as follows \cite{dzyaloshinskii_theory_1970}:
\begin{equation}
    \label{eq:ELeq}
    \alpha(1 - \psi'^2)\sin2\psi - \psi''(1 - \alpha\cos2\psi) = 0, 
\end{equation}
where $\alpha = (K_3 - K_1)/(K_3 + K_1)$ represents the elastic anisotropy and thus governs nematic alignment.
Specifically, splay deformations are energetically more favorable than bend deformations when $\alpha > 0$, whereas bend deformations are more favorable when $\alpha < 0$.
Figure~\ref{fig:principle}(b, c) shows the nematic orientation $\phi$ obtained by numerically solving Eq.~\eqref{eq:ELeq} under the boundary conditions for a $+1/2$ defect: $\phi(0) = 0$ and $\phi(2\pi) = \pi$. 
The curves in Fig.~\ref{fig:principle}(b) depict the relationship between $\theta$ and $\phi$ defined in the polar coordinate system [Fig.~\ref{fig:image_analysis_flow}(d)], corresponding to the respective color maps in Fig.~\ref{fig:principle}(c).
When $\alpha = 0$, where splay and bend deformations are equally favorable, the $\theta$--$\phi$ curve in Fig.~\ref{fig:principle}(b) is linear; $\phi(\theta) = \theta/2$.
On the other hand, when $\alpha \neq 0$, the difference $\phi - \theta/2$ oscillates with a $360^\circ$ period.
Furthermore, by solving Eq.~\eqref{eq:ELeq} under the boundary conditions $\phi(\theta = 0) = 0$ and $\phi(\theta = 2\pi) = -\pi$, we can obtain nematic alignment $\phi$ for a $-1/2$ defect, around which the cell alignment rotates by $-180^\circ$. However, the angle change around a $-1/2$ defect due to elastic anisotropy is smaller than that around a $+1/2$ defect \cite{hudson_frank_1989}.
Therefore, we focus on $+1/2$ defects rather than $-1/2$ defects.

In previous studies \cite{blanch-mercader_integer_2021, hudson_frank_1989, zhang_interplay_2018}, elastic anisotropy was measured by fitting experimental data for $\phi$ to numerical solutions of Eq.~\eqref{eq:ELeq} under the boundary conditions for a $+1/2$ defect since the exact solution cannot be obtained in closed form.
However, when $|\alpha|$ is small, the closed form of $\phi$ around a $+1/2$ defect can  be obtained by a perturbation expansion for Eq.~\eqref{eq:ELeq} with respect to $\alpha$ as follows \cite{houston_role_2026, Ranganath1983}:
\begin{equation}
    \phi = \frac{\theta}{2} + \frac{3}{4}\alpha\sin\theta + \frac{3}{64}\alpha^2\sin2\theta + O(\alpha^3).
    \label{eq:perturbation}
\end{equation}
Thus, when $|\alpha| \ll 1$, the elastic anisotropy $\alpha$ can be precisely measured by fitting experimental data to Eq.~\eqref{eq:perturbation} up to the second order in $\alpha$.
In this study, Eq.~\eqref{eq:perturbation} is used for the estimation of $\alpha$ to reduce computational costs.

\section{Results}
\subsection{Analysis of actin filament alignment around a $+1/2$ topological defect}
\label{subsec:alignment_analysis}
To measure elastic anisotropy during differentiation, mouse myoblast cells (C2C12) were cultured on glass-bottom dishes coated with fibronectin (passage number 28, Sec.~\ref{sec:cell_culture}).
At a subconfluent state, the growth medium was replaced with differentiation medium (Day 0).
On Days 1, 3, and 5 following the medium change, cells were fixed and fluorescently stained for actin filaments, nuclei, and MyHC.
Phase-contrast and fluorescence microscopy images were then acquired for each sample [Days, 1, 3, and 5 in Fig.~\ref{fig:culture_experiment}(a--d)].
In the phase-contrast images [Fig.~\ref{fig:culture_experiment}(a)], cells became elongated and differentiated as the culture period progressed, which was confirmed by the observation that MyHC was not observed on Day 1 and was observed on Days 3 and 5 [Fig.~\ref{fig:culture_experiment}(d)].
To quantitatively evaluate the progression of differentiation, we measured the area fraction of MyHC-expressing cells [Fig.~\ref{fig:culture_experiment}(f)] by thresholding the intensity of the MyHC fluorescence images.
The results show that the area fraction was near zero on Day 1 and increased on Days 3 and 5, which indicates the myoblasts remained undifferentiated on Day 1, whereas differentiation progressed on Days 3 and 5.

\begin{figure*}[!t]
    \centering
    \includegraphics[width=\columnwidth]{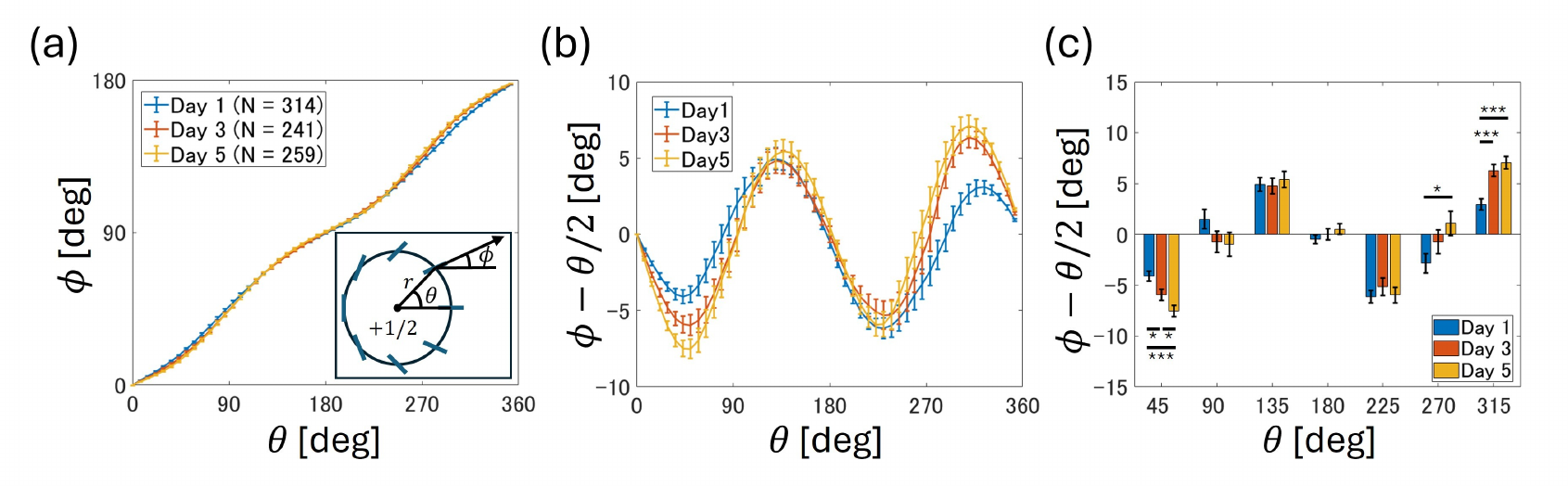}
    \caption{
        Orientation analysis of actin filaments.
        (a, b) Average $\phi$ (a) and $\phi - \theta/2$ (b) around a $+1/2$ topological defect on each culture day at the distance from the defect $r = 28.8\,\unit{\micro\metre}$.
        (c) Statistical analysis of alignment changes between culture days.
        * $p < 0.05$, ** $p < 0.01$, *** $p < 0.001$.
        The error bars correspond to the standard error (S.E.).
        $N$ denotes the number of $+1/2$ defects used to calculate the average $\phi$ in (a).
    }
    \label{fig:cell_alignment}
\end{figure*}

To quantify elastic anisotropy during myoblast differentiation, we analyzed cell alignment around a $+1/2$ defect based on the fluorescence images of actin filaments using the method described in Sec.~\ref{sec:image_analysis}.
For each $+1/2$ topological defect, the cytoskeletal orientation $\phi$ was calculated in the polar coordinates defined in Fig.~\ref{fig:image_analysis_flow}(d).
The averaged orientation angles $\phi$ and $\phi - \theta/2$ are shown in Fig.~\ref{fig:cell_alignment}(a, b) for each culture day. As shown in Fig.~\ref{fig:cell_alignment}(a), the graphs of $\phi - \theta/2$ oscillate with a $180^\circ$ period.
The orientation angles $\phi$ at $\theta = 45^\circ, 315^\circ$ exhibited differences between Day 1 (before differentiation) and Days 3 and 5 (after differentiation).
Welch's $t$-test performed on $\phi$ across culture days at $\theta$ intervals of $45^\circ$ from $45^\circ$ to $315^\circ$ confirmed statistically significant differences at $\theta = 45^\circ$ and $315^\circ$ before and after differentiation [Fig.~\ref{fig:cell_alignment}(c)].

\begin{figure}[!t]
    \centering
    \includegraphics[width=0.7\columnwidth]{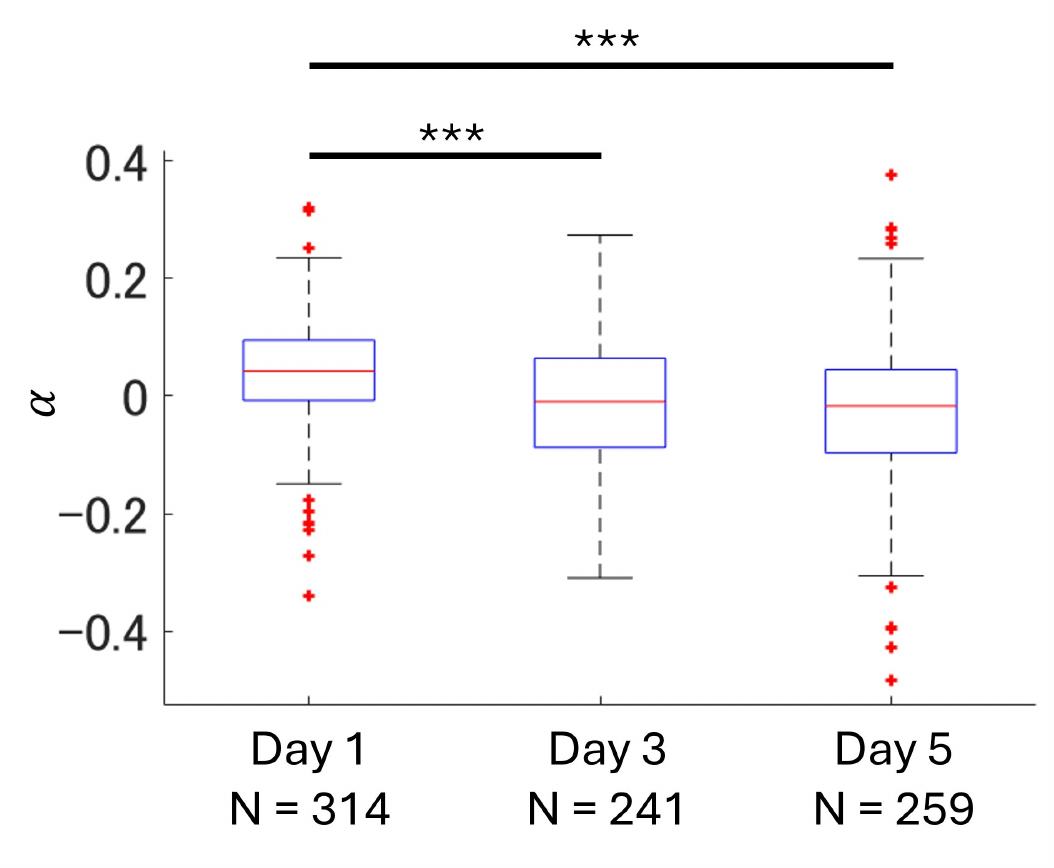}
    \caption{
        Elastic anisotropy $\alpha$ obtained from the curve fitting.
        * $p < 0.05$, ** $p < 0.01$, *** $p < 0.001$.
        The red points indicate outliers.
    }
    \label{fig:measure_elasticity}
\end{figure}

Based on Eq.~\eqref{eq:perturbation}, the elastic anisotropy $\alpha = (K_3 - K_1)/(K_3 + K_1)$ was measured for each observed $+1/2$ topological defect by fitting the experimental cytoskeletal orientation $\phi$ around the defect to the theoretical expression~\eqref{eq:perturbation}.
Figure~\ref{fig:measure_elasticity} presents the measurement results based on the cytoskeletal orientation $\phi$ at $r = 28.8\,\unit{\micro\metre}$, as defined in Fig.~\ref{fig:image_analysis_flow}(d).
Welch's $t$-test performed on $\alpha$ across culture days confirmed statistically significant differences between Day 1 (before differentiation) and Days 3 and 5 (after differentiation).
Table~\ref{tab:measure} presents the averages and standard errors corresponding to $\alpha$ in Fig.~\ref{fig:measure_elasticity} for each culture day.
The average values of $\alpha$ decreased as myoblast differentiation progressed.

\begin{table}[!t]
    \centering
    \caption{
        Elastic anisotropy $\alpha$ obtained from the curve fitting.
    }
    \begin{tabular}{lcc} \hline
         & Average & S.E. \\ \hline
         Day 1 & $+0.040$ & $0.005$ \\
         Day 3 & $-0.010$ & $0.007$ \\
         Day 5 & $-0.025$ & $0.008$ \\ \hline
    \end{tabular}
    \label{tab:measure}
\end{table}

\begin{figure}[htbp]
    \centering
    \includegraphics[width=0.5\columnwidth]{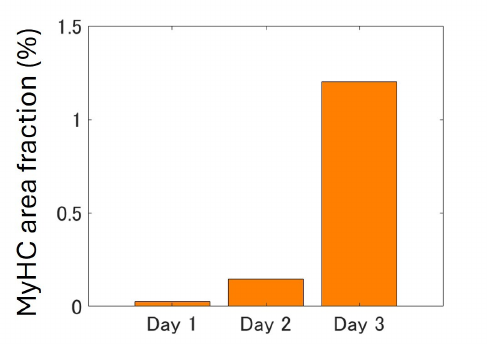}
    \caption{
        Area fraction of MyHC-expressing cells for the separate experiment with a different culture start date and passage number.
    }
    \label{fig:myhc_260422}
\end{figure}

\begin{figure}[htbp]
    \centering
    \includegraphics[width=1.0\columnwidth]{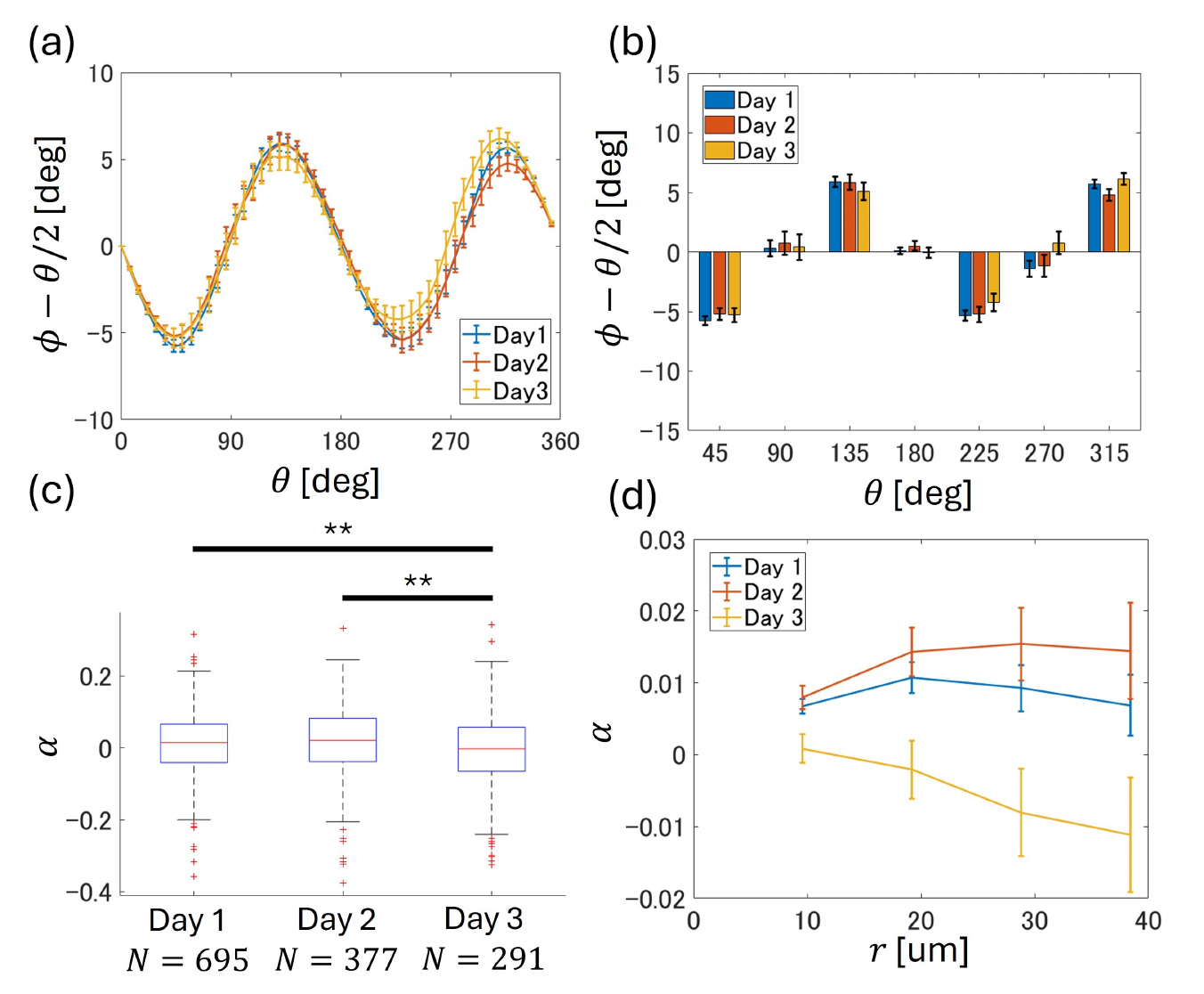}
    \caption{
        Alignment analysis of actin filaments for the separate experiment with a different culture start date and passage number.
        (a, b) Average $\phi$ around a $+1/2$ defect on each culture day at the distance from the defect $r = 28.8\,\unit{\micro\metre}$.
        $\phi - \theta/2$ is plotted by subtracting $\theta/2$, the reference angle of the orientation field around a $+1/2$ defect, from the orientation field $\phi$.
        (c) Elastic anisotropy $\alpha$ obtained from the curve fitting.
        (d) Variation of the elastic anisotropy $\alpha$ relative to the defect distance $r$.
        * $p < 0.05$, ** $p < 0.01$, *** $p < 0.001$.
        The error bars correspond to the standard error.
        $N$ denotes the number of $+1/2$ defects used to calculate the average $\phi$ in (c).
    }
    \label{fig:260422}
\end{figure}

\begin{figure}[htbp]
    \centering
    \includegraphics[width=0.9\columnwidth]{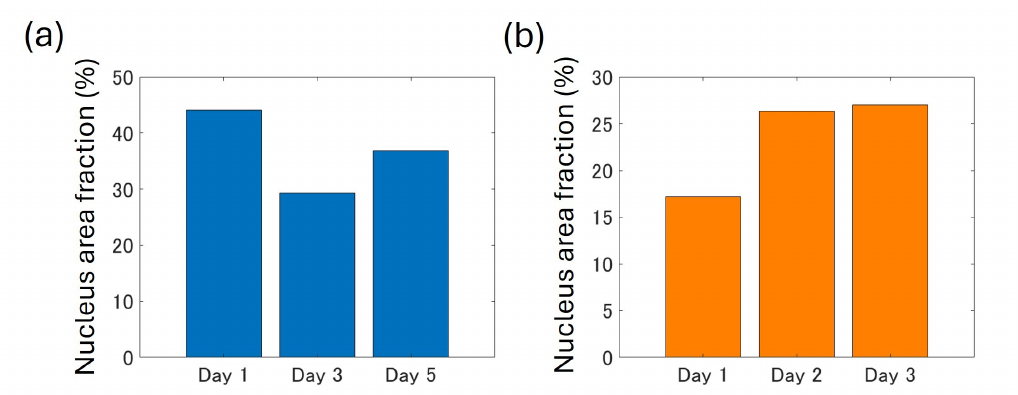}
    \caption{
        (a, b) Nuclear area fraction for the separate experiments in (a) Fig.~\ref{fig:cell_alignment} and (b) Fig.~\ref{fig:260422}.
    }
    \label{fig:nuclear_area_fraction}
\end{figure}

To confirm reproducibility, a separate experiment was performed with a distinct culture start date and passage number (passage number 32, Sec.~\ref{sec:cell_culture}).
The area fraction of MyHC-expressing cells from the separate experiment [Fig.~\ref{fig:myhc_260422}] indicates that the myoblasts remained undifferentiated on Days 1 and 2, with differentiation occurring on Day 3.
Figure~\ref{fig:260422}(a--c) and Table~\ref{tab:260422} present the results of an alignment analysis of actin filaments for the experiment.
Unlike in Fig.~\ref{fig:cell_alignment}(c), no significant difference was observed in cell orientation angles before and after differentiation [Fig.~\ref{fig:260422}(b)].
However, Fig.~\ref{fig:260422}(c) and Table~\ref{tab:260422} show that the average value of $\alpha$ statistically significantly decreased after differentiation (Day 3) compared with that before differentiation (Days 1 and 2). 
Notably, this statistically significant decrease in $\alpha$ was also observed in the main experiment [Fig.~\ref{fig:measure_elasticity} and Table~\ref{tab:measure}].
Although the cell orientation $\phi - \theta/2$ has a large $\sin 2\theta$ component [Figs.~\ref{fig:cell_alignment}(b) and \ref{fig:260422}(a)], the elastic anisotropy $\alpha$ is determined by the $\sin \theta$ component of $\phi - \theta/2$, as described in Eq.\eqref{eq:perturbation}.
This discrepancy might account for the significant difference observed in Fig.~\ref{fig:260422}(c), which was absent in Fig.~\ref{fig:260422}(b).
Although the elastic anisotropy $\alpha$ in Table~\ref{tab:measure} monotonically decreased from Day 1 to Days 3 and 5,  $\alpha$ increased between Days 1 and 2; however, there was no statistical difference between Days 1 and 2, as shown in Table~\ref{tab:260422} and Fig.~\ref{fig:260422}(c).
To examine a potential factor for the difference in $\alpha$, we investigated the cell density based on DAPI fluorescence images because the number of $+1/2$ defects on Day 1 also differed [$N$ in Fig.~\ref{fig:measure_elasticity} and Fig.~\ref{fig:260422}(c)] and a lower cell density leads to a higher defect density \cite{sarkar_crisscross_2023, duclos_topological_2017}.
A difference in the nuclear area fraction was observed on Day 1 between the two experiments [Fig.~\ref{fig:nuclear_area_fraction}], indicating that cell density was responsible for the difference in $\alpha$ on Day 1 between these experiments.
Despite the difference on Day 1, the decrease in $\alpha$ between Days 1 and 3 was reproducibly observed across the two independent experiments.

\begin{figure*}[!t]
    \centering
    \includegraphics[width=\columnwidth]{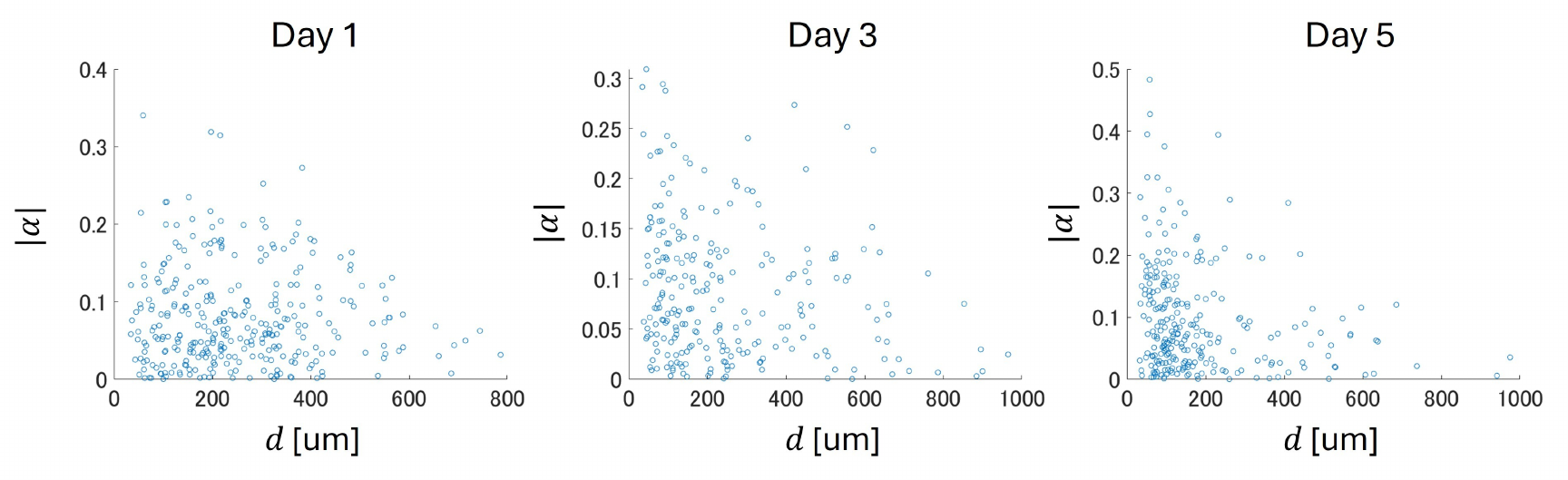}
    \caption{
        Scatter plot of the distance from the nearest-neighbor defect, $d$, versus the absolute value of the elastic anisotropy, $|\alpha|$.
    }
    \label{fig:d_alpha}
\end{figure*}

Although the theoretical expression~\eqref{eq:perturbation} used to measure elastic anisotropy $\alpha$ assumes that a single $+1/2$ topological defect exists, other defects were present in the observed nematic alignment of actin filaments, which might have affected the measurement of $\alpha$.
Therefore, we evaluated the influence of coexisting defects on the measured value of $\alpha$ for each $+1/2$ topological defect.
Figure~\ref{fig:d_alpha} presents a scatter plot of the distance from the nearest-neighbor defect, $d$, versus the absolute value of the elastic anisotropy, $|\alpha|$.
The correlation coefficients between $d$ and $|\alpha|$ for Days 1, 3, and 5 are $-0.043, -0.192,$ and, $-0.209$, respectively.
Because Fig.~\ref{fig:d_alpha} does not exhibit significant negative correlations, it can be considered that coexisting defects have a negligible effect on the measured $\alpha$.

\subsection{Effect of spatial scale on measured elastic anisotropy}
\label{subsec:scale}

\begin{figure}[!t]
    \centering
    \includegraphics[width=0.7\columnwidth]{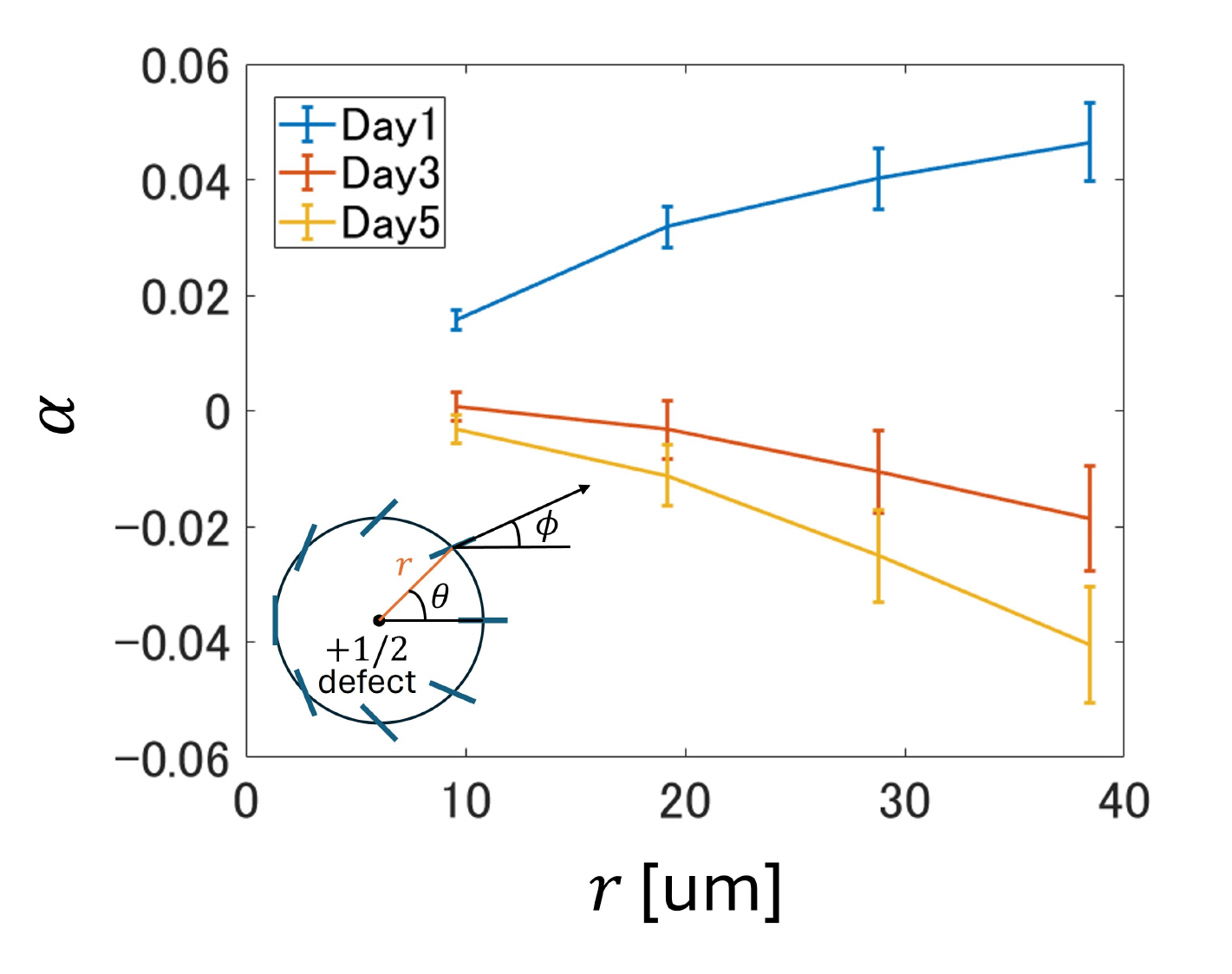}
    \caption{
        Variation of the elastic anisotropy $\alpha$ relative to the defect distance $r$.
    }
    \label{fig:r_alpha}
\end{figure}

Up to this point, we have presented results obtained under fixed conditions for image processing parameters, namely the distance from the defect and the subwindow size in the structure tensor analysis, which are related to the spatial scale around a $+1/2$ defect.
In this section, we examine the robustness of the measured $\alpha$ values when varying these parameters.

The radial distance $r$ from a defect should be selected within a range larger than the defect core and smaller than the angular correlation length \cite{murali_splay_2025}. 
Since there is some degree of freedom in this selection, we investigated a trend in $\alpha$ when varying the radial distance $r$, as shown in Fig.~\ref{fig:r_alpha}.
While the measured values of $\alpha$ depended on the distance $r$ from the defect, the decreasing trend in $\alpha$ during differentiation remained consistent.
This tendency was also confirmed in the separate experiment [Fig.~\ref{fig:260422}(d)].

In the structure tensor analysis, the subwindow length determines the spatial scale for coarsening the cell orientation \cite{puspoki_transforms_2016}, and is typically determined based on the width \cite{ienaga_geometric_2023} or length \cite{kawaguchi_topological_2017} of the cell.
Since the width and length of myoblasts changes during differentiation \cite{arya_notch_2013}, we present the estimation results for $\alpha$ obtained using a subwindow length of $43.3\,\unit{\micro\metre}$ [Fig.~\ref{fig:tensor90} and Table~\ref{tab:tensor90}].
Although the range of the measured $\alpha$ in Fig.~\ref{fig:tensor90}(c) is narrower than that in Fig.~\ref{fig:measure_elasticity}, the decrease in $\alpha$ during differentiation is a common trend across the two results, as shown in Tables~\ref{tab:measure} and \ref{tab:tensor90}.
Figure~\ref{fig:tensor90}(d) presents the variation of the elastic anisotropy $\alpha$ relative to the defect distance $r$ evaluated with a subwindow length of $43.3\,\unit{\micro\metre}$. 
Similar to Fig.~\ref{fig:r_alpha}, Fig.~\ref{fig:tensor90}(d) indicates a decreasing trend in $\alpha$ during differentiation.

Based on the above results, it can be concluded that the elastic anisotropy $\alpha$ robustly decreased during differentiation when varying the two image processing parameters, which are related to the spatial scale around a $+1/2$ defect.

\section{Discussion}
\label{sec:discussion}
In this study, we quantified the elastic anisotropy of myoblasts during differentiation and demonstrated that the elastic anisotropy $\alpha$ statistically significantly decreased as myoblast differentiation progressed.
Blanch-Mercader et al. \cite{blanch-mercader_integer_2021} determined the elastic anisotropy of myoblasts to be $K_1/K_3 = 0.95$ (i.e. $\alpha = +0.026$).
In addition, they concluded that splay and bend deformations are almost equally favorable in the case of myoblasts because $|\alpha|$ is sufficiently small [from $-0.024$ to $+0.040$,  Table~\ref{tab:measure}].
In contrast to their study, our findings revealed that while the elastic anisotropy of myoblasts $\alpha$ remained small throughout differentiation, it decreased statistically significantly, indicating that myoblasts increasingly favor bend deformation as differentiation progresses.

\begin{figure}[!t]
    \centering
    \includegraphics[width=1.0\columnwidth]{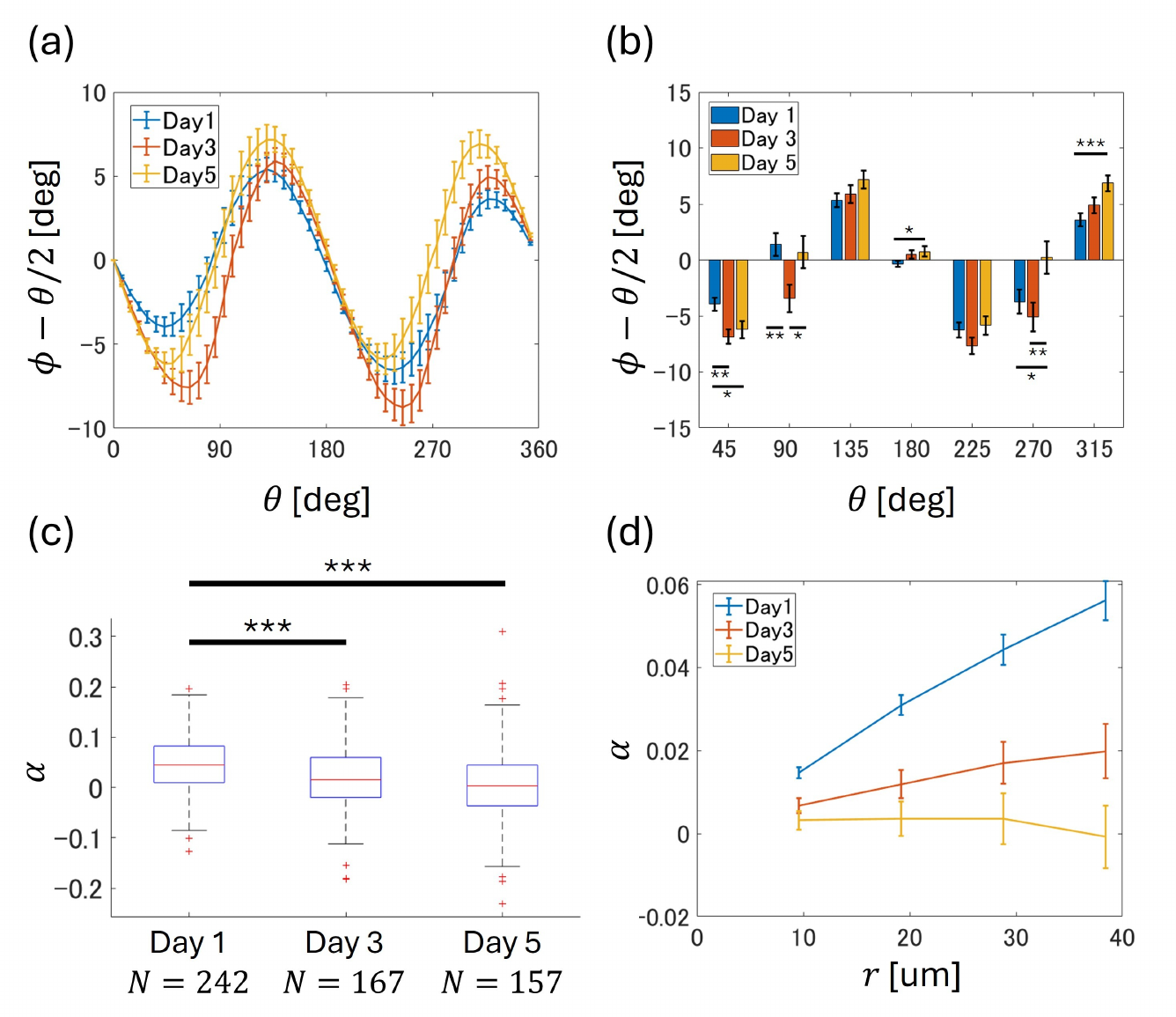}
    \caption{
        Alignment analysis of actin filaments evaluated with a subwindow length of $43.3\,\unit{\micro\metre}$ in the structure tensor analysis.
        (a, b) Average $\phi$ around a $+1/2$ defect on each culture day at the distance from the defect $r = 28.8\,\unit{\micro\metre}$.
        $\phi - \theta/2$ is plotted by subtracting $\theta/2$, the reference angle of the orientation field around a $+1/2$ defect, from the orientation field $\phi$.
        (c) Elastic anisotropy $\alpha$ obtained from the curve fitting.
        (d) Variation of the elastic anisotropy $\alpha$ relative to the defect distance $r$.
        * $p < 0.05$, ** $p < 0.01$, *** $p < 0.001$.
        The error bars correspond to the standard error.
        $N$ denotes the number of $+1/2$ defects used to calculate the average $\phi$ in (c).
    }
    \label{fig:tensor90}
\end{figure}

As shown in Sec. \ref{subsec:scale}, the measured elastic anisotropy $\alpha$ varied depending on the distance from the $+1/2$ topological defect and the subwindow length used in the structure tensor analysis.
Our analysis could not measure the absolute values of the elastic anisotropy $\alpha$ due to the dependency on the image processing parameters, which is a limitation of our study.
Nevertheless, the decrease in $\alpha$ during differentiation was well reproduced for other subwindow lengths in the structure tensor analysis [Fig.~\ref{fig:tensor90}(c) and Table~\ref{tab:tensor90}], in a separate experiment [Fig.~\ref{fig:260422} and Table~\ref{tab:260422}], and at other distances from $+1/2$ topological defects [Figs.~\ref{fig:r_alpha}, \ref{fig:tensor90}(d), and \ref{fig:260422}(d)]. 

A possible reason for the change toward favoring bend deformation as myoblast differentiation progressed is the elongation of intracellular actin filaments during differentiation.
Zhang et al. \cite{zhang_interplay_2018} measured the elastic anisotropy of a two-dimensional nematic liquid crystal system composed of actin filaments at an oil-water interface.
When the length of actin filaments $l$ is sufficiently short relative to the persistence length ($\sim 17\,\unit{\micro\metre}$ \cite{ott_measurement_1993}) and the filaments can be viewed as rigid rods (i.e., $l < 2\,\unit{\micro\metre}$), Zhang et al. showed that increasing $l$ from $1$ to $2\,\unit{\micro\metre}$ changes the system from favoring bend deformation ($K_3/K_1 = 0.51, \alpha = -0.324$) to favoring splay deformation ($K_3/K_1 = 2.13, \alpha = +0.361$).
On the other hand, when the filament length $l$ is comparable to the persistence length and the actin filaments exhibit flexibility (i.e., $l > 2\,\unit{\micro\metre}$), Zhang et al. demonstrated that increasing $l$ to $10\,\unit{\micro\metre}$ changes the system back to favoring bend deformation ($K_3/K_1 = 0.28, \alpha = -0.562$).
In this study, we quantified the change in the elastic anisotropy of myoblasts during differentiation by analyzing the orientation of intracellular actin filaments.
In a myoblast, multiple actin filaments form stress fibers, the length of which is estimated to be $5.4\,\unit{\micro\metre}$ before differentiation \cite{charrier_desmin_2016}.
Moreover, stress fibers are thought to extend parallel to the long axis of the cell during myoblast differentiation \cite{yamamoto_myotube_2008}.
The persistence length of myoblast stress fibers is predicted to be larger than that of actin filaments due to bundle formation \cite{claessens_actin-binding_2006}; no measured values have been reported.
However, considering the findings reported by Zhang et al. \cite{zhang_interplay_2018}, our results indicate that the length of stress fibers in myoblasts became longer in the range where the fiber length is comparable to their persistence length.
The increased flexibility resulting from fiber elongation is thought to be the reason for the change toward favoring bend deformation as myoblast differentiation progressed.

The range of measured values of elastic anisotropy $\alpha$ in this study [from $-0.024$ to $+0.040$, Table~\ref{tab:measure}] is narrower than that of the actin filament system reported by Zhang et al. \cite{zhang_interplay_2018} ($-0.562$ to $+0.361$).
This discrepancy may be attributed to the intracellular environment.
Specifically, the flexibility of stress fibers is thought to be constrained due to the presence of the cell membrane and cytoplasm, which do not exist in the actin filament system considered by Zhang et al. \cite{zhang_interplay_2018}.

It should be noted that differences exist between the experimental data for cell alignment around a $+1/2$ topological defect [Figs.~\ref{fig:cell_alignment}(a, b), \ref{fig:260422}(a), and \ref{fig:tensor90}(a)] and the theoretical expression [Fig.~\ref{fig:principle}(b, c) and Eq.~\eqref{eq:perturbation}].
The main component of the experimental data for $\phi - \theta/2$ is a $\sin2\theta$ wave [Figs.~\ref{fig:cell_alignment}(b), \ref{fig:260422}(a), and \ref{fig:tensor90}(a)].
In contrast, the main component of the theoretical expression is a $\sin\theta$ wave as shown in Fig.~\ref{fig:principle}(b) and Eq.~\eqref{eq:perturbation}.
The $\sin2\theta$ component in the experimental data is thought to represent a feature that is not accounted for in Eq.~\eqref{eq:perturbation}, such as the finite size of individual cells.
In future work, we will model the cell population as nematic liquid crystals, taking into account the finite size of cells, to determine the cause of the oscillation in the $\phi - \theta/2$ graphs.

\section{Conclusion}
\label{sec:conclusion}
This study quantified the elastic anisotropy of myoblasts during differentiation.
We demonstrated that cell alignment undergoes a statistically significant change during differentiation, as quantified by measuring elastic anisotropy using a nematic liquid crystal model.
Specifically, our findings show that the elastic anisotropy $\alpha$ of myoblast robustly decreases during differentiation, which means that cell populations vary toward favoring bend deformation as differentiation progresses. 
Elastic anisotropy could thus serve as a biomarker for evaluating myoblast differentiation.
Furthermore, considering the elongation of intracellular stress fibers during differentiation, our results suggest that the decrease in $\alpha$ is compatible with that observed in the reconstructed actin filament system when the filament length is comparable to the persistence length \cite{zhang_interplay_2018}.

Because elastic anisotropy changes during differentiation, it could serve as a physical biomarker for non-invasively evaluating myoblast differentiation based on microscopy images.
More specifically, the degree of myoblast differentiation is commonly evaluated by immunofluorescence staining of specific marker proteins expressed during muscle differentiation, such as MyoD or MyHC \cite{cordelle_skeletal_2025}.
However, immunofluorescence staining of marker proteins requires cell fixation or genetic modification, both of which are highly invasive and make live-cell imaging difficult.
On the other hand, our findings indicate that the degree of cell differentiation can be evaluated with low invasiveness by quantifying elastic anisotropy based on cell alignment in phase-contrast images; this will be considered in our future work.

\section*{Author Contributions}
T.T. and H.M. designed this study. T.T. and H.M. collected the data. T.T., T.N., and H.M. made the framework for the image analysis and parameter estimation. T.T. and H.M. analyzed the data and drafted the manuscript. All authors reviewed the manuscript and gave final approval for publication.

\section*{Conflict of Interest}
The authors declare no competing interests.

\section*{Data Availability}
Data and underlying codes for this article will be available in Zenodo after acceptance for publication.

\section*{Acknowledgments}
This research was supported by JST PRESTO (Grant Number JPMJPR24KB) and JSPS KAKENHI (Grant Numbers JP23H00086 and JP2600897).

\section*{Appendix: Supplementary Tables and Figures}

\begin{table}[htbp]
    \centering
    \caption{
        Elastic anisotropy $\alpha$ for the separate experiment with a different culture start date and passage number.
    }
    \begin{tabular}{lcc} \hline
         & Average & S.E. \\ \hline
         Day 1 & $+0.009$ & $0.003$ \\
         Day 2 & $+0.015$ & $0.005$ \\
         Day 3 & $-0.008$ & $0.006$ \\ \hline
    \end{tabular}
    \label{tab:260422}
\end{table}
\begin{table}[htbp]
    \centering
    \caption{
        Elastic anisotropy $\alpha$ obtained from the curve fitting with a subwindow length of $43.3\,\unit{\micro\metre}$ in the structure tensor analysis.
    }
    \begin{tabular}{lcc} \hline
         & Average & S.E. \\ \hline
         Day 1 & $+0.044$ & $0.004$ \\
         Day 3 & $+0.017$ & $0.005$ \\
         Day 5 & $+0.004$ & $0.006$ \\ \hline
    \end{tabular}
    \label{tab:tensor90}
\end{table}

\bibliographystyle{unsrt}
\bibliography{references}

\end{document}